\documentclass[conference]{IEEEtran}
\IEEEoverridecommandlockouts
\usepackage{cite}
\usepackage{amsmath,amssymb,amsfonts}
\usepackage{graphicx}
\usepackage{algorithm}
\usepackage{algcompatible}

\usepackage{textcomp}
\usepackage{xcolor}
\usepackage{colortbl}
\usepackage{booktabs}
\usepackage{subfig}
\usepackage[a4paper, total={184mm,239mm}]{geometry}
\def\BibTeX{{\rm B\kern-.05em{\sc i\kern-.025em b}\kern-.08em
    T\kern-.1667em\lower.7ex\hbox{E}\kern-.125emX}}
\usepackage{hyperref}
\usepackage{balance}

\newcommand{\Design}{\texttt{\textbf{HELIOS}}}

\begin{document}

\title{HELIOS: An HBM-Based Architecture for End-to-End Hyperdimensional Computing}



\author{\IEEEauthorblockN{Ahmed Mamdouh}
\IEEEauthorblockA{\textit{Bellini College of AICC} \\
\textit{University of South Florida}\\
Tampa, USA \\
ahmed749@usf.edu}
\and
\IEEEauthorblockN{Sabrina Hassan Moon}
\IEEEauthorblockA{\textit{Bellini College of AICC} \\
\textit{University of South Florida}\\
Tampa, USA \\
ms38@usf.edu}
\and
\IEEEauthorblockN{John Taylor Maurer}
\IEEEauthorblockA{\textit{Bellini College of AICC} \\
\textit{University of South Florida}\\
Tampa, USA \\
johnmaurer@usf.edu}
\and
\IEEEauthorblockN{Dayane Reis}
\IEEEauthorblockA{\textit{Bellini College of AICC} \\
\textit{University of South Florida}\\
Tampa, USA \\
dayane3@usf.edu}
}

\maketitle


\begin{abstract}
Hyperdimensional computing (HDC) represents information in a high-dimensional space, offering advantages over deep neural networks (DNNs) such as compact models, robustness to soft errors, and the ability to perform one/few-shot learning without significant accuracy loss. Despite its potential, encoding data into hyperdimensional representations is bottlenecked by data movement between processors and memory in conventional systems. Processing-in-memory (PIM) mitigates this by embedding computation near or within memory, reducing latency and energy consumption. High-Bandwidth Memory (HBM) is a 3D-stacked DRAM technology that provides high internal bandwidth and bank-level parallelism, making it well suited for data-intensive workloads. In this work, we present \Design, the first hyperdimensional in-HBM system for fast and energy-efficient classification. By performing encoding, training, and inference near memory, \Design~eliminates off-chip data movement and fully exploits bank-level parallelism, achieving up to 39.5$\times$ training speedup over a CPU and up to 3.2$\times$ over a GPU. For inference, near-memory parallelism delivers even larger gains, reaching up to 1247.6$\times$ over the CPU and up to 100.0$\times$ over the GPU. These performance improvements come with energy reductions of over three orders of magnitude, while maintaining minimal impact on memory capacity, demonstrating \Design’s hardware and energy-efficient performance on datasets such as MNIST, ISOLET, UCIHAR, and LANG.
\end{abstract}


\section{Introduction}

Recent advances in artificial intelligence (AI) and machine learning (ML), particularly in deep neural networks (DNNs), have led to significant societal and economic impact. However, the deployment of DNNs requires substantial computational resources. Hyperdimensional computing (HDC) has recently emerged as an alternative learning paradigm that employs high-dimensional and holographic representations inspired by neural processes in the human brain. Compared to DNNs, HDC offers several advantages, including smaller model sizes, resilience to soft errors, and support for one-shot or few-shot learning with minimal accuracy degradation in certain application domains \cite{ge2020classification}. These characteristics make HDC an attractive candidate for AI workloads on resource-constrained platforms.

\begin{figure}[t]
\centerline{\includegraphics[width=0.7\columnwidth]{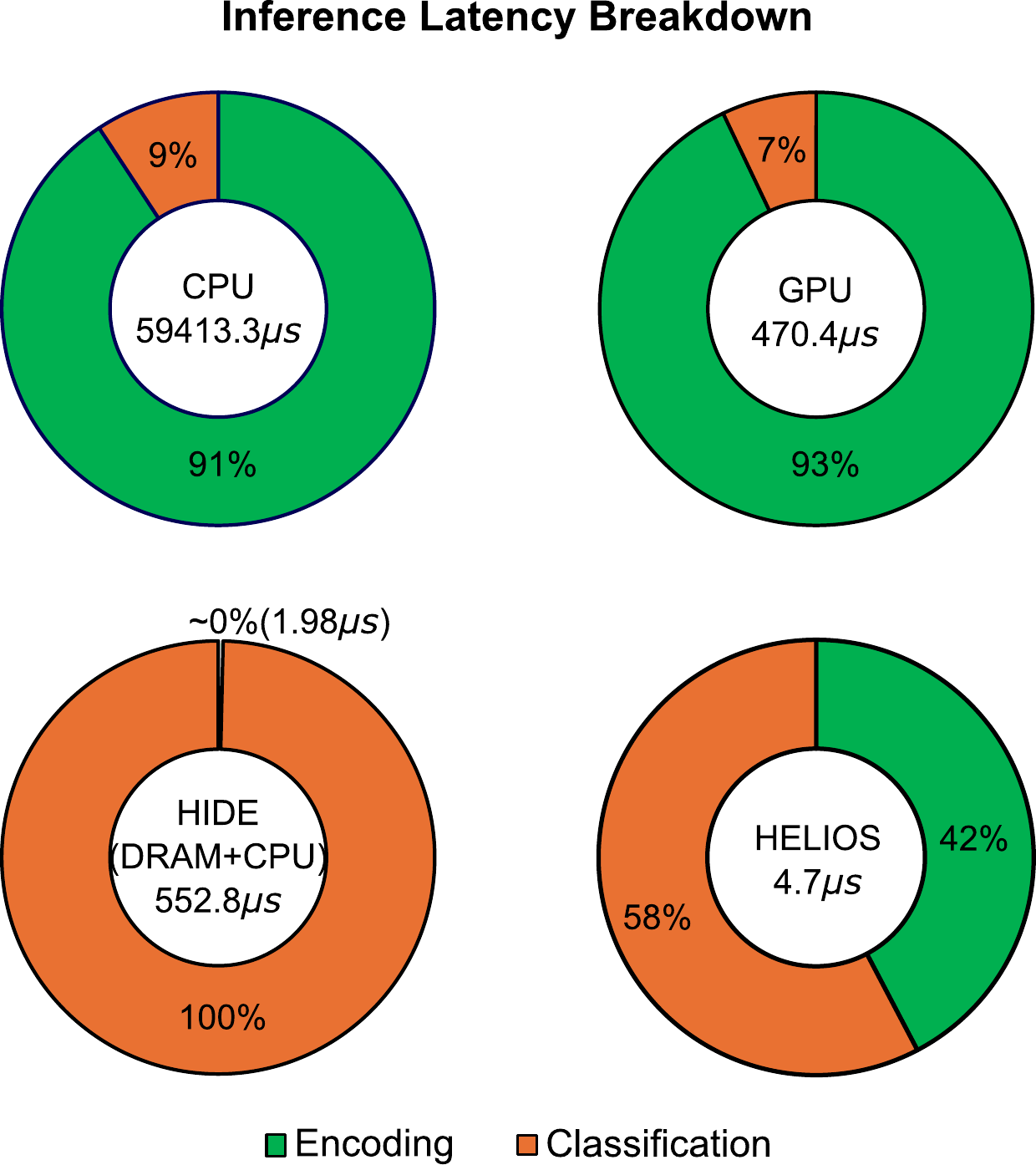}}
\caption{Inference Latency breakdown of a HDC system on different devices. (Encoder: Record-based, D: 8K, Dataset: MNIST).}
\label{fig:HDC_Latency_Breakdown}
\end{figure}

Despite relying primarily on simple Boolean operations, HDC involves encoding input data into high-dimensional hypervectors (HVs), often with dimensionalities as large as 10,000. These HVs are typically represented using binary, bipolar, or low-precision integer formats, which can introduce non-negligible precision loss. Moreover, the high dimensionality of HVs creates significant latency and energy challenges on conventional hardware platforms, largely due to frequent data transfers between memory and processing units. Balancing computational efficiency with representation accuracy therefore remains a key challenge in practical HDC systems.

To address these limitations, both algorithmic and architectural solutions have been explored. On the software side, prior work has proposed hybrid HDC systems based on unary bit-streams to enable lightweight computation \cite{aygun2024uhd}, as well as adaptive retraining techniques to improve classification accuracy \cite{hernandez2021onlinehd}. From a hardware perspective, processing-in-memory (PIM) architectures have been investigated as a means to reduce data movement by integrating computation directly within memory. PIM-based HDC accelerators have been realized using both conventional CMOS technology and emerging memory technologies such as resistive RAM (ReRAM). For example, \cite{sabrina} presents an SRAM-based accelerator for outlier detection. However, SRAM-based approaches are limited by array size and density, which restrict scalability to larger datasets. ReRAM-based accelerators \cite{liu2019hdc, liu2024reram, moon2025rex} offer an alternative, but they suffer from inefficient write operations, scalability challenges, and the need for custom fabrication processes.

In contrast, in-DRAM processing leverages the high density and intrinsic parallelism of commodity DRAM to perform bulk bitwise operations directly within memory arrays \cite{seshadri2017ambit, oliveira2024mimdram, hajinazar2021simdram}. This approach aligns well with the element-wise operations and high-dimensional nature of HDC workloads, making in-DRAM processing a promising platform for HDC acceleration.

Recent advances in 3D-stacked memory technologies, such as High-Bandwidth Memory (HBM), provide an additional opportunity to further improve the efficiency of memory-centric computing systems. By vertically stacking multiple DRAM dies on top of a logic layer, HBM offers extremely high internal bandwidth and massive bank-level parallelism within a compact footprint. These properties make HBM particularly well suited for data-intensive ML workloads, where frequent memory accesses and data movement often dominate execution time and energy consumption. Consequently, integrating near-memory computation within HBM stacks has emerged as a promising direction for accelerating AI workloads while minimizing costly data transfers between memory and external processors \cite{lee2021hardware,kang2025sparsepim,sohn20161}.


In this work, we proposed \Design, an HBM-based architecture for end-to-end HDC. As shown in Fig.~\ref{fig:HDC_Latency_Breakdown}, inference latency in conventional CPU and GPU implementations is dominated by the encoding stage, as these systems are fundamentally memory-bound due to frequent data movement between memory and compute units. \Design~exploits DRAM’s capability for parallel bulk bitwise operations \cite{seshadri2017ambit} to perform encoding directly within memory, effectively eliminating this bottleneck and transforming the execution into a compute-bound problem where classification (i.e. the dot-product operation) becomes dominant. Prior in-DRAM approaches such as HIDE \cite{mamdouh2025hide} partially address this challenge by accelerating encoding in memory; however, the reliance on the CPU for classification introduces a new bottleneck that limits overall performance and can even result in slower execution than GPU-based implementations. In contrast, \Design~places dedicated training and inference engines near the memory banks, enabling accumulation, similarity computation, and classification to be performed close to the data, thereby supporting efficient end-to-end HDC execution within the HBM stack.

The contributions of our work are as follows: (1)~We propose \Design, an end-to-end HBM-based HDC architecture that integrates in-DRAM encoding with near-bank training and inference engines, enabling full in-HBM execution of the HDC pipeline. (2)~We present an optimized hardware mapping for in-DRAM HDC encoding that leverages DRAM parallelism and bank-level granularity to maximize memory utilization without degrading model accuracy. (3)~We evaluate the proposed architecture against both CPU and GPU systems, demonstrating significant performance and energy efficiency improvements at the system level across multiple classification workloads.

\Design~achieves substantial performance and energy efficiency improvements for classification across different datasets (i.e., MNIST~\cite{lecun2010mnist}, ISOLET~\cite{cole1990isolet}, UCIHAR~\cite{anguita2013public}, LANG~\cite{rahimi2016robust}). By performing encoding, training, and inference entirely near the DRAM banks using triple-row activation (TRA), \Design~eliminates off-chip data movement and fully exploits bank-level parallelism. During training, \Design~achieves up to 39.5$\times$ speedup over the CPU and up to 3$\times$ over the GPU. For inference, near-bank parallelism delivers much larger gains, reaching up to 1247.6$\times$ over the CPU and up to 100.0$\times$ over the GPU. These performance improvements translate to dramatic energy reductions: GPU inference consumes up to 5.7$mJ$ per sample, whereas near-bank execution requires only up to 7.37$\mu J$, representing over three orders of magnitude reduction; similar trends are observed during training. By performing encoding, classification, and training in-HBM, \Design~achieves these gains with minimal impact on memory capacity compared to prior GEMM-capable PIM designs, highlighting its hardware and energy efficient performance.

The rest of this paper is organized as follows: Section~\ref{sec:Background} provides a brief overview of HDC, HBM, and in-DRAM computing. Section~\ref{sec:Methodology} presents the \Design~architecture, detailing its components and operations. Section~\ref{sec:Results} evaluates the performance of the accelerator through simulations and comparisons with existing approaches. Finally, Section~\ref{sec:Conclusion} summarizes the contributions of this work and concludes the paper.

\section{Background}
\label{sec:Background}

\begin{figure}[t]
\centerline{\includegraphics[width=1\columnwidth]{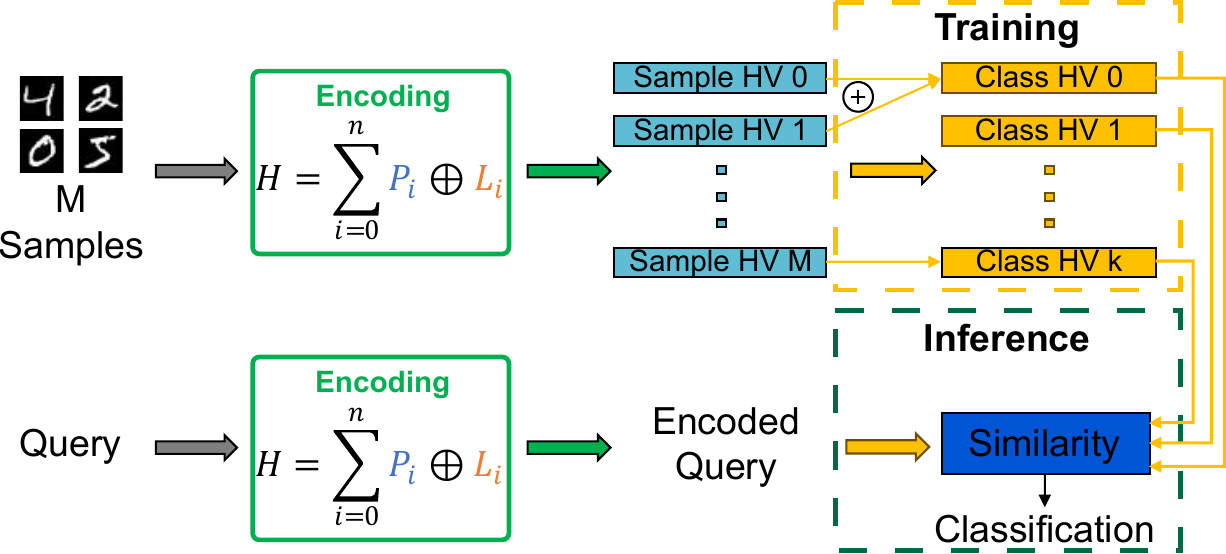}}
\caption{Overview of a HDC system.}
\label{fig:HDC_background}
\end{figure}


\subsection{Hyperdimensional Computing}
HDC typically involves three key steps: \textbf{Encoding}, \textbf{Training}, and \textbf{Inference}, as illustrated in Fig.~\ref{fig:HDC_background}.

\subsubsection{Encoding}
In HDC, input data are first projected into high-dimensional HVs, typically with dimensionality on the order of \textit{D=10K}. This process, known as encoding, transforms raw input features into HV representations that can be either binary or non-binary. In this work, we adopt a non-binary bipolar representation, where $HV \in \{-1, +1\}^D$, as it has been shown to achieve higher classification accuracy than binary encodings \cite{ge2020classification}.

Prior work describes two primary encoding strategies: record-based encoding and $n$-gram-based encoding. Record-based encoding, illustrated in Eq.~\ref{eq:record}, maps each feature of an input sample to a corresponding position HV (\textit{$P_i$}), where $1 \leq i \leq n$. 

\begin{equation}
\label{eq:record}
H = L_1\oplus P_1 + L_2\oplus P_2 +...+ L_n\oplus P_n
\end{equation}

Position HVs are pseudo-randomly generated to represent feature indices, such as pixel locations, while maintaining near-orthogonality among themselves. Feature values are encoded using level HVs (\textit{$L_i$}), where $1 \leq i \leq m$, which capture the magnitude of each feature, such as pixel intensity. Each feature value is mapped to one of $m$ quantization levels, and the corresponding level HV is selected accordingly. Level HVs are generated through controlled random bit flipping and exhibit increasing correlation between neighboring levels \cite{aygun2023learning}. 

The sample HV representing an input sample is formed by combining the position and level HVs for all features. This is achieved through element-wise binding of position and level HVs, followed by a summation across all features. In HDC terminology, element-wise multiplication corresponds to \textit{binding}, while summation is referred to as \textit{bundling}.


\textcolor{black}{
Unlike record-based encoding, $n$-gram encoding is designed for modalities where feature order carries semantic meaning, such as text, speech, and time-series data. Instead of processing features independently, it captures \emph{local sequential dependencies} by aggregating consecutive elements within a sliding window of size $n$. Each window forms an $n$-gram; for example, a trigram ($n=3$) combines three adjacent features $(L_1, L_2, L_3)$ into a single HV. As the window slides forward, overlapping grams are generated, enabling continuous modeling of temporal and contextual correlations~\cite{rahimi2016hyperdimensional}.
}

\textcolor{black}{
To preserve positional order, permutation operators $\rho^k$ are applied to the level HVs, yielding the $n$-gram HV:
\begin{equation}
H = L_1 \oplus \rho L_2 \oplus \rho^2 L_3 \oplus \cdots \oplus
\rho^{n-1} L_n.
\end{equation}
}
\textcolor{black}{
Here, $\rho$ denotes a fixed permutation operator, commonly implemented as a circular shift. Successive permutations ensure that identical feature values appearing at different relative positions produce distinct representations, thereby embedding order information within the HV space. Binding then integrates the permuted HVs into a unified, context-aware representation.
}

Overall, $n$-gram encoding models sequential structure by jointly embedding feature values and their relative ordering, making it well-suited for temporally structured data.


\begin{figure*}[t]
\centerline{\includegraphics[width=2\columnwidth]{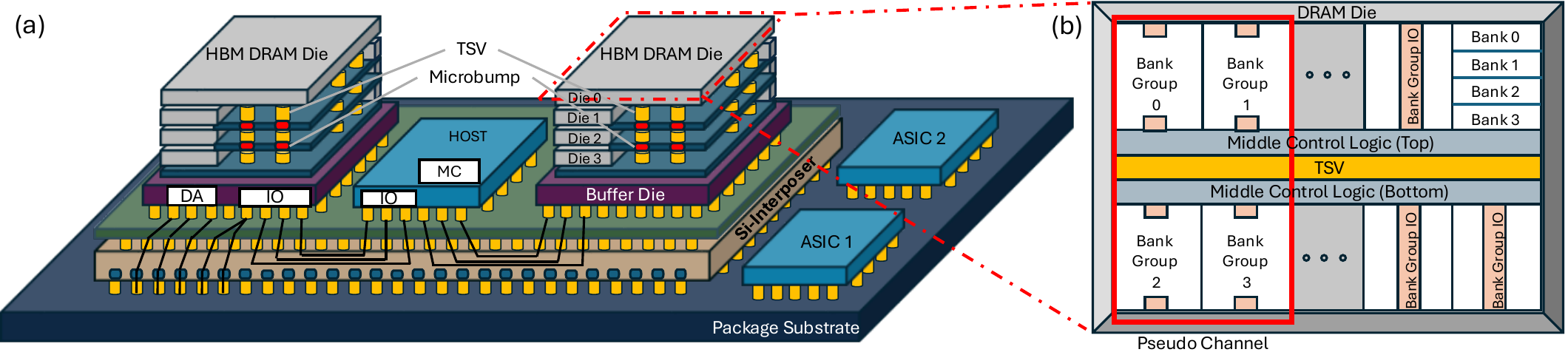}}
\caption{Hierarchical organization of a 3D-stacked HBM system.
(a) System-level integration of HBM stacks and host on a silicon interposer. (b) Internal DRAM die organization with bank groups and TSV connections. 
}
\label{fig:HBM}
\end{figure*}

\subsubsection{Training}
Once input samples are encoded into HVs, training constructs a representative HV for each class, known as a \emph{class HV}. A common approach forms each class HV by summing all sample HVs belonging to that class~\cite{hernandez2021onlinehd}. Although this accumulation-based method is simple and computationally efficient, it does not always yield optimal classification performance. To improve accuracy, prior work has proposed enhanced training strategies that selectively update class HVs based on the informativeness of incoming samples, resulting in more discriminative models~\cite{imani2019adapthd, hernandez2021onlinehd, imani2019binary}.

Supporting training directly within memory can be particularly beneficial for HDC systems because HVs are high dimensional. During training, transferring encoded sample HVs between memory and a host processor introduces significant data movement overhead, which can dominate both latency and energy consumption. Performing accumulation and fine-tuning operations directly in memory keeps data close to where they are stored, reducing off-chip communication while maintaining the low-complexity arithmetic characteristic of HDC. This approach also enables efficient online training on edge devices, where energy efficiency and limited memory bandwidth are key constraints.

\subsubsection{Inference}
Inference is the final stage of HDC classification and involves assigning a class label to a query by measuring its similarity to the trained class HVs. Depending on the HV representation, different similarity metrics are employed. Binary HVs typically use Hamming distance, while non-binary representations rely on cosine similarity or dot-product computations \cite{ge2020classification}. The class whose HV exhibits the highest similarity to the query is selected as the predicted label.

\subsection{Processing-In-Memory with HBM}

\subsubsection{HBM organization}

HBM follows a similar hierarchical organization to conventional DRAM but extends it through 3D stacking and wide I/O interfaces. In a typical system-in-package configuration (Fig.~\ref{fig:HBM}), a single processor is integrated alongside two or four HBM stacks on an interposer, enabling high-bandwidth communication between the compute die and memory. Each HBM stack consists of multiple DRAM dies vertically integrated using through-silicon vias (TSVs) and connected to a buffer die. Commercial HBM devices are commonly available in 2H, 4H, and 8H configurations, corresponding to stacks with two, four, or eight DRAM dies, respectively \cite{sohn20161}.

Within each stack, memory is divided into multiple independent channels, and each channel contains several banks. Similar to conventional DRAM, banks are composed of multiple subarrays organized into rows and columns. However, HBM significantly increases internal bandwidth by providing a much wider data interface per channel and supporting pseudo-channels, which allow higher levels of concurrency and parallel access.

The 3D-stacked structure of HBM enables compute logic to be placed either in the base die or near the banks on the DRAM dies, facilitating near-bank processing with reduced data movement. In our design, compute units are positioned adjacent to DRAM banks, as in \cite{lee2021hardware}, allowing us to exploit both bank-level and subarray-level parallelism while minimizing off-chip communication. This organization enables efficient in-memory execution of HDC operations while preserving the hierarchical structure and high internal bandwidth advantages of HBM.

\subsubsection{TRA-based PIM designs}
A number of prior studies have explored processing-in-memory designs implemented directly within DRAM arrays (e.g., \cite{hajinazar2021simdram, oliveira2024mimdram}). Most of these approaches build upon the AMBIT framework \cite{seshadri2017ambit}, which enables in-DRAM logic using the triple-row activation (TRA) mechanism. TRA simultaneously activates three rows within a DRAM subarray, and the resulting voltage on the bitline reflects the majority value stored across the three cells. For example, if two of the activated rows contain a logical ‘1’, the resulting charge difference on the bitline is positive, effectively realizing a majority-of-three operation.

By activating two rows containing operand data along with a third row initialized to a constant logical value, AMBIT can implement basic logic functions. Specifically, configuring the third row to logical ‘0’ or ‘1’ enables AND and OR operations, respectively. In addition, AMBIT supports NOT operations through the use of a dual-contact cell. Together, these primitives allow AMBIT-based designs to realize any bitwise logic directly within DRAM.

\subsubsection{In-DRAM data transfers}

The binding operations described in Eq.~\ref{eq:record} are inherently independent, which makes them well suited for parallel execution within DRAM. However, intermediate data movement within the memory array is still required to collect and bundle results produced by different processing elements. Prior work such as LISA \cite{lisa} and Shared-PIM \cite{shared_pim} proposes mechanisms for transferring data between subarrays within the same DRAM bank, which can be leveraged by \Design~to manage these dependencies.

LISA introduces dedicated links between neighboring subarrays using additional transistors, enabling direct data copying between adjacent regions. While effective for nearby transfers, this approach incurs higher latency for non-adjacent subarrays and requires computation to be stalled during data movement. In contrast, Shared-PIM \cite{shared_pim} employs a bank-level bus shared across all subarrays through reserved rows. This shared bus enables fast data transfers between all subarrays without interrupting ongoing computation within the arrays. In this work, we assume the availability of the Shared-PIM bank-level bus to support efficient in-DRAM data transfers.

\subsubsection{HBM-based PIM designs}

Beyond DRAM-array PIM designs, recent works have explored integrating compute capabilities within 3D-stacked memories such as HBM. These architectures leverage the bank-level parallelism along with the high internal bandwidth of HBM stacks to accelerate data-intensive workloads, particularly DNNs. For example, prior work has proposed HBM-based PIM systems that integrate programmable compute engines within the memory stack to execute machine learning kernels while minimizing off-chip data movement \cite{lee2021hardware}. Similarly, recent architectures such as SparsePIM and other HBM-based accelerators demonstrate how near-memory compute units can exploit the massive bank-level parallelism and internal bandwidth of HBM to efficiently accelerate matrix-vector and tensor operations common in DNN inference and training \cite{kang2025sparsepim, kwon202125}. These designs highlight the growing trend toward tightly coupling computation with high-bandwidth memory to overcome the memory wall problem in modern AI workloads.
\section{Methodology}
\label{sec:Methodology}



This section presents the proposed end-to-end HDC architecture implemented within a HBM stack. The objective of the proposed design is to execute the complete HDC pipeline, encoding, training, and inference in-HBM in order to minimize off-chip data movement and improve system efficiency.

\subsection{Data Representation}

The \Design~design employs bipolar HVs in the encoding process, where $HV \in \{-1, +1\}^D$. In traditional CPU or GPU systems, bipolar HVs are typically stored using many bits per element, depending on system precision, such as 8-bit signed integers. However, since bipolar data representation is inherently two-valued, using many bits per element could be avoided, as it leads to inefficient memory usage. In this work, each HV element is encoded using a single bit, with logic 1 representing $-1$ and logic 0 representing $+1$. This representation preserves the bipolar semantics of HDC while significantly reducing storage requirements and internal data movement, making it well suited for in-memory encoding.

During training, encoded sample HVs are accumulated into 16-bit signed integer class weights. This accumulation is performed using integer adders, which enables efficient implementation in near-bank digital logic. After training is completed, the accumulated values are normalized and converted to FP16 class weights. This normalization step is performed by the host CPU outside the memory stack. Since normalization is executed only once at the end of training, implementing dedicated hardware for this operation within the memory would be inefficient in terms of area and resource utilization. The resulting FP16 class weights are then stored in memory and used during inference.

This hybrid representation enables accurate learning while maintaining an efficient memory format for in-memory operations. Encoding operates directly on the single-bit HVs, and training relies on low-cost integer arithmetic. As a result, expensive floating-point operations are required only during the classification stage. This design choice reduces memory footprint, limits internal data movement, and increases the degree of parallelism between DRAM subarrays while preserving model accuracy.

\subsection{In-DRAM Encoding}

\begin{figure}[t]
\centerline{\includegraphics[width=1\columnwidth]{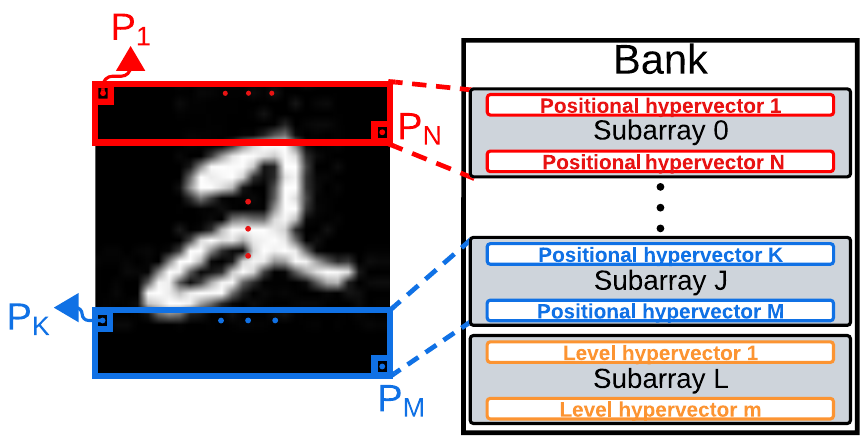}}
\caption{Mapping of the position and level HVs to a DRAM bank.}
\label{fig:mapping}
\end{figure}

\begin{figure}[t]
\centerline{\includegraphics[width=1\columnwidth]{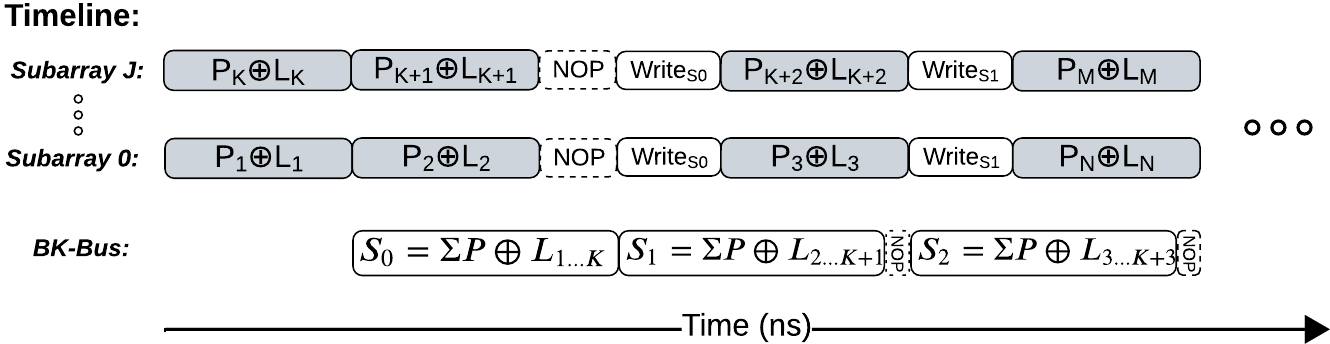}}
\caption{Execution timeline of Record-based encoding with our \Design~design.}
\label{fig:timeline}
\end{figure}

As described in Sec \ref{sec:Background}, HDC encoding consists of two main operations: \textit{binding} and \textit{bundling}.

\subsubsection{Binding} The binding operation for bipolar HVs corresponds to element-wise multiplication, which can be implemented as an element-wise XOR operation, as shown in prior work \cite{aygun2023learning, ge2020classification}. Since the proposed design represents bipolar HVs using a single bit per dimension, binding can be executed in parallel across all dimensions using bulk bitwise operations. These operations leverage the in-DRAM computation primitives introduced in \cite{seshadri2017ambit}, enabling high-throughput execution by exploiting the inherent massive parallelism of DRAM arrays.

\subsubsection{Bundling} 
\label{bundling}
The bundling operation in a HDC system with bipolar representation is usually implemented using element-wise summation followed by sign-based quantization \cite{aygun2024uhd}, making it functionally equivalent to the element-wise majority function defined in Eq.~\ref{eq:MAJ}, where (A,B,...,I) are HVs and X is the resulting bundled HV. 

\begin{equation}
\label{eq:MAJ}
X = Majority(A,B,C,D,E,F,G,H,I)
\end{equation}

\Design's use of the TRA method enables straightforward implementation of majority-3 functions. However, bundling in HDC generally involves hundreds of HVs, with the exact number depending on the dataset's feature size. To handle this, the feature HVs are grouped in sets of three. The majority-3 function can be applied iteratively, using two operands and a partial result from the previous iteration, until a single final result ($X$) is obtained, as shown in Eq.~\ref{eq:MAJ-3}. 


\begin{equation}
\label{eq:MAJ-3}
\begin{split}
Pr1 = Majority\text{-}3(A,B,C)\\
Pr2 = Majority\text{-}3(Pr1,D,E)\\
Pr3 = Majority\text{-}3(Pr2,F,G)\\
X = Majority\text{-}3(Pr3,H,I)\\
\end{split}
\end{equation}


However, this approach does not always produce a correct result. For example, consider calculating the majority of \{A=1, B=1, C=1, D=0, E=0, F=0, G=1, H=0, I=1\} (for simplicity, this example uses bits instead of HVs). Using the majority voter in Eq.~\ref{eq:MAJ}, the result would be `Logic 1'. In contrast, applying the method from Eq.~\ref{eq:MAJ-3}, which starts with $Majority\text{-}3 \{1,1,1\}$, followed by $Majority\text{-}3 \{1,0,0\}$, $Majority\text{-}3 \{0,0,1\}$, and finally $Majority\text{-}3 \{0,0,1\}$, yields a final output of `Logic 0'. This output does not correctly reflect the majority of A, B, C, D, E, F, G, H, I. The discrepancy arises because the method in Eq.~\ref{eq:MAJ-3} does not account for the cumulative weight of the partial results. For example, $Pr1$ is treated as a single bit in the computation of $Pr2$, even though $Pr1$ is effectively a combination of A, B, and C.

To address this issue, instead of using the method in Eq.~\ref{eq:MAJ-3}, we introduce a modification by separating the HVs from the partial results (Eq.~\ref{eq:MAJ-3_2}). In the first iteration, we perform majority-3 on all input HVs in parallel, and in subsequent iterations, we apply majority-3 to the partial results from the previous iteration. This ensures that each iteration processes exclusive data. In our example, this means computing $Pr1$=$Majority\text{-}3 \{1,1,1\}$, $Pr2$=$Majority\text{-}3 \{0,0,0\}$, and $Pr3$=$Majority\text{-}3 \{1,0,1\}$ concurrently. In the following iteration, we compute $X$=$Majority\text{-}3 \{Pr1,Pr2,Pr3\}$, yielding `Logic 1', which is the correct result for $Majority(A,B,C,D,E,F,G,H,I)$.

\begin{equation}
\label{eq:MAJ-3_2}
\begin{split}
Pr1 = Majority\text{-}3(A,B,C)\\
Pr2 = Majority\text{-}3(D,E,F)\\
Pr3 = Majority\text{-}3(G,H,I)\\
X = Majority\text{-}3(Pr1,Pr2,Pr3)\\
\end{split}
\end{equation}

Though this method can reduce the occurrence of errors, it does not eliminate them. That is because this method does not differentiate between the cases $Majority\text{-}3 \{0,0,1\}$, and $Majority\text{-}3 \{0,0,0\}$, both resulting in `Logic 0', which means the single 1 is unaccounted for. 
Therefore, extensive testing is done to validate and fully assess the effectiveness of our bundling method, which is described in Sec.~\ref{lab:sec_validation}.

\subsubsection{Record-based Mapping}
\textcolor{black}{Record-based encoding begins with the position and level HVs $P_i, L_i$  stored row-wise within the DRAM banks, as shown in Fig.~\ref{fig:mapping}. In this example, subarray $0$ stores $\{P_1, ..., P_N\}$ representing the first set of pixels $\{1, ..., N\}$ in the image, up to subarray $J$ storing $\{P_K, ..., P_M\}$for the last set of pixels $\{K, ..., M\}$ in the image. Since position HVs encode positional information, which remains consistent across many samples, the same position HVs are re-used for encoding different samples. The same pixel location in two different images will map to the same position HV because they occupy the same position. For instance, the first pixel of all samples will correspond to $P_1$, the second pixel corresponds to $P_2$, and so on. Position HVs are divided equally across the subarrays within a bank to be re-used in binding operations.}

\textcolor{black}{Across many images, pixels sharing the same position may not have the same value, depending on their intensity. Consequently, level HVs are not statically assigned to the subarrays in the same way as position HVs. Instead, we store the $m$ level HVs in a designated subarray $L$ as displayed in Fig.~\ref{fig:mapping}. Before binding, depending on the intensity of a given pixel in the image, the corresponding level HV is copied to the subarray holding the corresponding position HV. For instance, if the first pixel has a intensity of 255, and this intensity corresponds to level HV $L_m$, a row copy operation is performed to copy $L_m$ to subarray $0$ where the corresponding positional HV $P_1$ is stored. For each sample, additional latency is incurred from copying $n$ level HVs, where $n$ is the size of the feature set. With both the corresponding level and positional HVs stored within the same subarray, binding of these HVs can be performed using the in-DRAM computation primitives and the results are stored within the same subarray.}

\textcolor{black}{From Eq.~\ref{eq:record}, binding operations are independent and can be computed in parallel across subarrays $0$ to $J$. To maximize resource utilization within the DRAM bank, we establish a pipeline between the subarrays and the \textit{BK-Bus} from \cite{shared_pim}, where binding is performed within the subarrays while bundling of the binding results is performed on the bus. Fig.~\ref{fig:timeline} shows a generalized timeline of the binding and bundling operations to perform encoding with \Design. First, across subarrays $0$ through $J$, binding of postion and level HVs $P_1 \oplus L_1, \cdots, P_K \oplus L_K$ is performed in parallel. Once the first set of binding is complete, the bus begins to perform bundling on all the binding results, creating a partial result $S_0 = \Sigma P \oplus L_{1 \dots K}$ while the subarrays begin computing the next set of binding operations. Since the bundling operation on the bus takes slightly longer than the binding operations of the subarrays, a waiting period, denoted \textit{NOP}, on the subarrays occurs. When bundling completes, a copy of the results need to be stored back into all subarrays, requiring the subarrays to perform a write operation as the second bundling begins. Since the total time required to write the partial result into subarray and then perform the next binding operation is now larger than the time it takes for a bundling on the bus to complete, the bus experiences a brief \textit{NOP}. Subsequent binding and bundling operations continue in this latter manner until all partial sums $\{S0, S1, ...\}$ have been computed. The bundling operation on all partial sums continues until one sample HV remains.}

\subsubsection{N-Gram Mapping}
\textcolor{black}{The $n$-gram encoding operation fundamentally relies on repeated permutation and binding to capture sequential correlations among features. To eliminate the overhead of runtime permutation (i.e., circular shift), our design assumes that input HVs are pre-permuted using position-dependent permutation operators. For trigram encoding ($n=3$), three position-dependent HV sets are generated offline using permutation operators $\rho^0$, $\rho^1$, and $\rho^2$. These shifted HV replicas are organized row-wise across independent DRAM subarrays. By encoding positional shifts directly into the memory layout, the architecture eliminates the need for dynamic permutation and the associated shifter logic. During execution, trigram construction exploits subarray-level parallelism and row-local data movement. Since all permuted HV replicas are pre-stored within each subarray, computation proceeds without inter-subarray accesses. }

\textcolor{black}{Consider three consecutive feature HVs $(hv_i, hv_{i+1}, hv_{i+2})$. The compute unit first performs row-copy operations to transfer $\rho^2 hv_i$ and $\rho^1 hv_{i+1}$ from their resident rows into a designated compute row within the same subarray. An in-memory binding operation (XOR) then produces an intermediate HV:
\begin{equation}
T_1 = \rho^2 hv_i \oplus \rho^1 hv_{i+1}.
\end{equation}
Next, $\rho^0 hv_{i+2}$ is copied into the compute row and bound with $T_1$:
\begin{equation}
T_2 = T_1 \oplus \rho^0 hv_{i+2}.
\end{equation}
As the sliding window advances, subsequent trigrams are constructed without explicit data reshuffling, since positional shifts are already embedded in the stored HV replicas.}

\textcolor{black}{Upon completion of binding, the trigram HVs are transferred via the BK-Bus to three designated subarrays reserved for bundling operation. This staged data movement decouples binding and bundling operations while preserving pipeline efficiency. Within the bundling subarrays, aggregation is performed using the iterative majority-3 reduction scheme described in Sec.~\ref{bundling}. The transferred partial HVs first produce intermediate HVs within the bundling subarrays. The BK-Bus then performs the majority-3 reduction to generate the final bundled HV across these subarrays, which is subsequently written back to the subarray for continued processing.}


\subsection{The \Design~Architecture}

\begin{figure*}[t]
\centerline{\includegraphics[width=2\columnwidth]{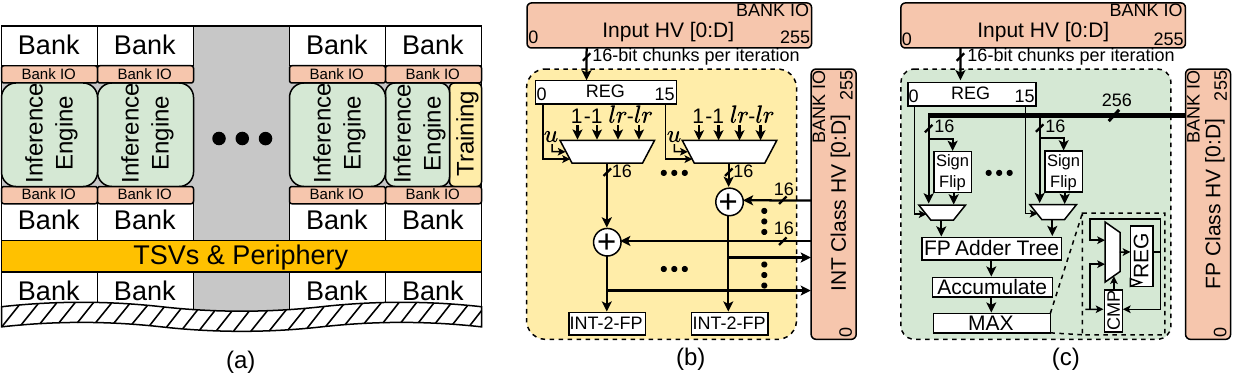}}
\caption{(a) HBM DRAM Die Organization, (b) Near-Bank Training Engine, (c) Near-Bank Inference Engine}
\label{fig:hardware}
\end{figure*}


The proposed \Design~architecture integrates HDC operations across two levels of the HBM stack: DRAM subarrays and near-bank digital logic. Fig.~\ref{fig:hardware} illustrates the overall composition of \Design~on an HBM DRAM die. As described in sec \ref{sec:Background}, HDC's execution flow consists of three stages; \textbf{Encoding}, \textbf{Training}, and \textbf{Inference}. In the proposed design, encoding is performed inside DRAM banks to exploit subarray-level parallelism as discussed earlier, while training and inference operations are executed by lightweight digital logic placed near the banks as illustrated in Fig.~\ref{fig:hardware}(a). For each bank pair within the HBM DRAM die, we integrate an inference engine that exploits parallel access to both banks: one bank streams the encoded sample HVs, while the other provides the class HVs. This dual-bank organization maximizes memory bandwidth utilization and improves overall inference throughput. Unlike inference, training requires frequent updates of class HVs. Hence, to avoid coherence and synchronization overheads, training is performed serially using a single engine across two banks, one bank for encoding and one for class HV storage. Restricting updates to a single bank eliminates inter-bank communication and simplifies control logic. Once training is complete, the class HVs are replicated across other banks to enable parallel inference. Given the low complexity and infrequent nature of training, this serialized approach has minimal impact on overall performance.

By localizing computation within HBM, \Design~eliminates repeated transfers between memory and external processors, which are a primary source of latency and energy overhead in conventional HDC systems.

\subsubsection{Near-Bank Training Engine}
The simplest form of training in HDC constructs class HVs by accumulating encoded sample HVs belonging to the same class. Performing this accumulation on a host processor would require transferring high-dimensional data outside the memory stack, resulting in significant communication overhead.

Although this accumulation-based training is computationally inexpensive, it does not always achieve the highest classification accuracy. To address this limitation, prior work has proposed enhanced training methods that improve model accuracy \cite{imani2019adapthd, hernandez2021onlinehd, imani2019binary}. While these approaches provide better accuracy, they introduce increased computational complexity by incorporating floating-point operations and iterative update mechanisms. Such requirements make them costly to implement in hardware-constrained environments and diminish one of the key advantages of HDC, namely its low computational complexity. To balance accuracy and hardware efficiency, this work adopts an \textit{integer-only single-pass training} mechanism that maintains competitive model performance while minimizing implementation cost. Encoded sample HVs are accumulated using low-precision integer adders, avoiding floating-point operations during training.

Algorithm~\ref{alg:training} describes the proposed training mechanism, which extends simple accumulation with an additional fine-tuning step to improve classification performance. The learning rate ($lr$) is an integer input to the system and controls the magnitude of updates during training. For each training sample, the encoded HV is first accumulated into its corresponding class HV, forming an initial representation. The sample is then classified using the current set of class HVs. Since training is performed using integer values while classification operates in FP16 precision, an INT16-to-FP16 conversion unit is employed to convert class HVs prior to classification. If the prediction is correct, no further updates are performed. However, in the case of a misclassification, the algorithm applies a corrective update: the encoded HV, scaled by the integer $lr$, is added to the correct class HV and subtracted from the incorrectly predicted class HV. This integer-based update rule incrementally pushes class HVs toward better separation in the hyperdimensional space, thereby improving classification accuracy while avoiding the overhead of complex floating-point computations.

To minimize data movement, \Design~integrates a near-bank training engine that stores class HVs locally within the memory banks. As shown in Fig.~\ref{fig:hardware}(b), the engine uses low-precision integer adders and simple control logic to efficiently perform both accumulation and conditional fine-tuning. The training datapath operates on 256-bit wide chunks, matching the native HBM bank I/O width, which allows each read or write to fully utilize the available bandwidth. When the update signal \textit{u} is LOW, the engine operates in accumulation mode: it adds or subtracts 1 from the class HV depending on the input sample bit, implementing bipolar accumulation. When the update signal \textit{u} is HIGH, the engine switches to fine-tuning mode, adjusting the class HV by adding or subtracting a specified integer $lr$ based on the sample bit. By performing these operations directly within the memory stack, the engine keeps intermediate data local, reducing off-chip transfers and enabling efficient large-scale online training.

To avoid coherence and synchronization issues during weight updates, training is performed serially using a single training engine and two memory banks, one dedicated to encoding and the other to class weight storage. All class HVs are maintained and updated locally by the engine, while other banks remain idle during the training phase. Each encoded sample is processed sequentially, and the corresponding accumulation and fine-tuning operations are applied directly to the stored class HVs. By restricting write access to a single bank, the design eliminates the need for inter-bank communication, atomic operations, or coherence mechanisms. This simplifies the hardware control logic and ensures deterministic updates. Given the low computational complexity of the proposed training mechanism and its relatively infrequent execution compared to inference, the impact on overall system performance is minimal.

\begin{algorithm}[t]
\caption{Training Algorithm}
\label{alg:training}
\begin{algorithmic}[1]
\REQUIRE Training samples $(x, y)$
\STATE Initialize all class HVs $C_c = 0$
\FOR{each sample $(x, y)$}
    \STATE $h \gets \text{Encode}(x)$
    \STATE $C_y \gets C_y + h$
    \STATE $\hat{y} \gets \text{Classify}(h, C)$
    \IF{$\hat{y} \neq y$}
        \STATE $C_y \gets C_y + lr \cdot h$
        \STATE $C_{\hat{y}} \gets C_{\hat{y}} - lr \cdot h$
    \ENDIF
\ENDFOR
\STATE Normalize $C$
\end{algorithmic}
\end{algorithm}


\subsubsection{Near-Bank Inference Engine}
The near-bank inference engine illustrated in Fig.~\ref{fig:hardware}(c) performs classification by computing the dot product between the encoded sample HV and the stored class HVs. Encoded samples are stored in the even memory banks, while the class HVs, represented in FP16 format, are stored in the odd banks. Unlike training, which is performed serially to avoid coherence issues, inference instantiates multiple inference engines across banks to fully exploit bank-level parallelism. Once encoding is completed, the engine simultaneously reads 256-bit chunks from both the sample and the corresponding class HV to initiate the dot-product computation.

Since the encoded HVs are binary and follow a bipolar representation, where a bit value of 0 corresponds to +1 and a bit value of 1 corresponds to -1, the multiplication operation can be simplified. Instead of performing explicit multiplications, the engine uses multiplexers to either pass the weight unchanged when the sample bit is 0 or apply a sign inversion when the sample bit is 1. This approach eliminates the need for multipliers and significantly reduces hardware complexity.

The selected values are then processed through a parallel adder tree to produce partial dot-product results for the 256-bit chunk. Since the full HV dimensionality exceeds the processing width, an accumulator aggregates the partial results across multiple cycles until the complete dot product for the current class is obtained.

After the dot product for a class is computed, it is compared with the maximum similarity score observed so far. A maximum-selection unit updates the stored maximum value and the corresponding class index if the current score is higher. This process is repeated sequentially for all classes. At the end of the comparison sequence, the class associated with the highest dot product is selected as the predicted label. By performing computation and comparison incrementally within the memory stack, the proposed design enables efficient high-throughput inference while minimizing data movement.

\section{Evaluation}
\label{sec:Results}


\begin{table}[]
\caption{HBM Configuration}
\label{tab:HBM_specs}
\centering
\resizebox{\columnwidth}{!}{
\begin{tabular}{|c|c|}
\hline
\textbf{\# of pCHs, \#Banks, \#Subarrays, Row-size}                                        & 16, 16/pCH, 32, 2KB                                                            \\ \hline
\textbf{\begin{tabular}[c]{@{}c@{}}HBM Timing\\ Parameters \textit{(ns)}\end{tabular}} & \begin{tabular}[c]{@{}c@{}}tck=2,  t\_RAS=34\\ t\_RP=14, t\_RC=48\end{tabular} \\ \hline
\end{tabular}
}
\end{table}

\subsection{Experimental Setup}
To evaluate the performance of our proposed \Design, on the software side, we simulate the encoder using the Torchhd library \cite{heddes2022torchhd} in Python for both training and inference on an Intel i9 13900k CPU and an NVIDIA RTX 4070Ti GPU. 
On the hardware side, the classification and training engines were synthesized using Cadence Genus with the NanGate 45nm open-cell library~\cite{knudsen2008nangate}. Since commercial HBM stacks are fabricated in an approximately 20nm process node~\cite{lee2021hardware}, we use DeepScaleTool~\cite{DeepScaleTool} to scale the synthesized results from 45nm to 22nm to closely match the target technology.

Table \ref{tab:HBM_specs} summarizes the HBM configuration adopted in this work, the timing parameters are based on the HBM2 JEDEC standard \cite{jedecHBM}. Although an HBM stack can include up to eight dies in an 8H configuration, as discussed in Section \ref{sec:Background}, in this work, we demonstrate HDC classification on a single HBM die. 
Therefore, the overall system throughput can be further improved by scaling the design across multiple dies.

\subsection{Validation of \Design's Bundling Method}
\label{lab:sec_validation}

\begin{figure}[t]
\centerline{\includegraphics[width=0.90\columnwidth]{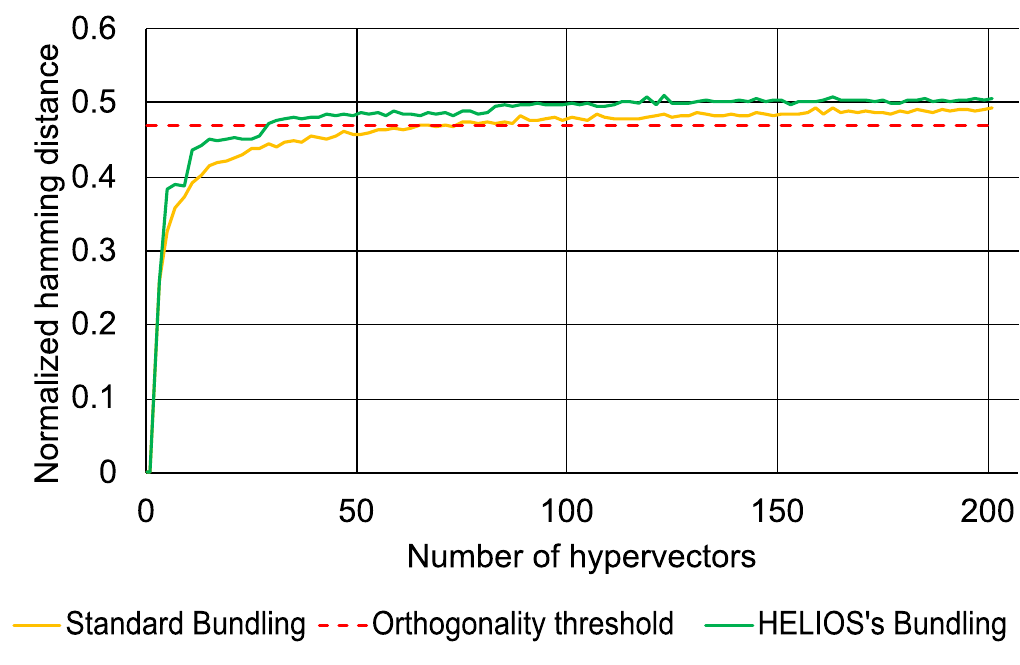}}
\caption{Validation of \Design's bundling method.}
\label{fig:Bundling_eval}

\end{figure}

Here, we evaluate the error introduced by \Design’s bundling mechanism. The objective of bundling is to combine multiple HVs into a single representative HV that remains as similar as possible to the original inputs \cite{ge2020classification}. Thus, the quality of a bundling technique can be assessed by measuring the similarity between each input HV and the resulting bundled HV. As reported in \cite{schmuck2019hardware}, for dimensionality \textit{D=10K}, the orthogonality threshold lies between 0.47 and 0.53. If the similarity between any input HV and the bundled HV exceeds this threshold, the representation is considered no longer maximally similar, indicating information degradation. Larger dissimilarity implies greater information loss.

Fig.~\ref{fig:Bundling_eval} presents the normalized Hamming distance for both the conventional bundling method and \Design’s bundling approach as the number of input HVs increases. The conventional method reaches the orthogonality threshold at roughly 70 HVs, meaning it can aggregate up to this number before information degradation occurs. In contrast, \Design’s bundling approach crosses the threshold earlier, at approximately 30 HVs. As more HVs are combined, both techniques gradually approach a normalized Hamming distance of 0.5. At higher counts, \Design~exhibits about 2.5\% greater dissimilarity than the standard method. Although this indicates slightly higher information loss, the difference remains small, and its effect on overall classification accuracy is expected to be limited. The impact on application-level accuracy is evaluated in the following section.

\begin{table}[t]
\caption{Datasets ($n$: Feature size, $k$: Number of classes)}
\label{tab:datasets}
\centering
\resizebox{0.96\columnwidth}{!}{
\begin{tabular}{@{}cccccc@{}}
\toprule
{\color[HTML]{000000} } \textbf{Dataset} &
  {\color[HTML]{000000} $n$} &
  {\color[HTML]{000000} $k$} &
  {\color[HTML]{000000} \textbf{\begin{tabular}[c]{@{}c@{}}Train\\      size\end{tabular}}} &
  {\color[HTML]{000000} \textbf{\begin{tabular}[c]{@{}c@{}}Test\\      size\end{tabular}}} &
  {\color[HTML]{000000} \textbf{Description}} \\ \midrule
\textbf{MNIST}  & 784 & 10 & 60,000 & 10,000 & Handwritten   Recognition \cite{lecun2010mnist}   \\ \midrule
\textbf{ISOLET} & 617 & 12 & 6,238  & 1,559  & Voice Recognition   \cite{cole1990isolet}         \\ \midrule
\textbf{UCIHAR} & 561 & 26 & 7,352  & 2,947  & Activity Recognition (Mobile) \cite{anguita2013public} \\ \midrule 
\textbf{LANG} & 128  & 21 & 210,032  &  21,000 & Language Recognition \cite{rahimi2016robust} \\ \bottomrule
\end{tabular}
}
\end{table}

\begin{table}[t]

\caption{Model Accuracy \textit{(D=8K)}}
\label{tab:results}
\centering
\begin{tabular}{@{}ccccccc@{}}
\toprule
\textbf{Dataset} &
  \textbf{\begin{tabular}[c]{@{}c@{}}Baseline\\\end{tabular}} &
  \textbf{\begin{tabular}[c]{@{}c@{}}\Design\end{tabular}} &
  \textbf{\begin{tabular}[c]{@{}c@{}}OnlineHD~\cite{hernandez2021onlinehd}\\      (single-pass)\end{tabular}}
   \\ \midrule
\textbf{MNIST}  & 82.74\% & 88.43\% & 91.70\% \\ \midrule
\textbf{ISOLET} & 84.78\% & 88.64\% & 89.26\% \\ \midrule
\textbf{UCIHAR} & 84.08\% & 87.79\% & 87.03\% \\ \midrule
\textbf{LANG} & 97.29\% & 97.73\% & 98.68\% \\ \bottomrule

\end{tabular}

\end{table}

\subsection{Application Level Evaluation}
We evaluate the classification accuracy achieved by our \Design~design for both training and testing on the different datasets listed in Table~\ref{tab:datasets}. Table \ref{tab:results} compares the classification accuracy of the proposed training approach against the baseline HDC model and single-pass Online-HD across four benchmark datasets. The baseline represents simple accumulation-based training, while Online-HD (single) corresponds to a more aggressive fine-tuning strategy.

The results show that the proposed method consistently improves accuracy over the baseline across all datasets. On MNIST, accuracy increases from 82.74\% to 88.43\%, while ISOLET improves from 84.78\% to 88.64\%. Similar gains are observed for UCIHAR, where accuracy increases from 84.08\% to 87.79\%. For the LANG dataset, which already achieves high baseline performance, the proposed method still provides a modest improvement from 97.29\% to 97.73\%. These results demonstrate that the integer-only fine-tuning mechanism effectively enhances class separability compared to simple accumulation.

Compared to single-pass Online-HD~\cite{hernandez2021onlinehd}, the proposed method achieves competitive performance while maintaining significantly lower computational complexity. Although Online-HD attains the highest accuracy on some datasets, the proposed approach narrows the accuracy gap without requiring floating-point operations, iterative optimization, or complex update rules. Notably, for ISOLET and UCIHAR, the proposed method achieves accuracy close to Online-HD, indicating that simple integer-scaled updates capture much of the benefit of more sophisticated training.

Overall, the results highlight that the proposed training mechanism provides a favorable trade-off between accuracy and hardware efficiency. It significantly outperforms baseline accumulation while approaching the performance of more complex online learning methods, making it well suited for near-memory implementation where low complexity and energy efficiency are critical.

\begin{figure}[t]
\centerline{\includegraphics[width=0.9\columnwidth]{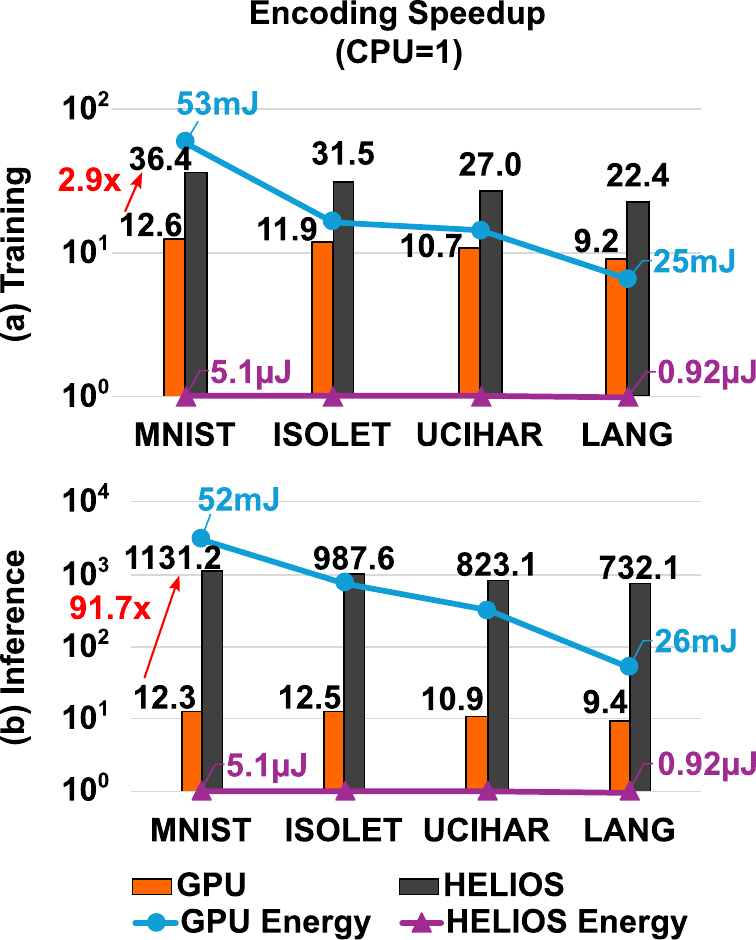}}
\caption{\Design's speedup and energy improvements for encoding compared to a GPU system. }
\label{fig:encoding_results}
\end{figure}

\begin{figure}[t]
\centerline{\includegraphics[width=0.9\columnwidth]{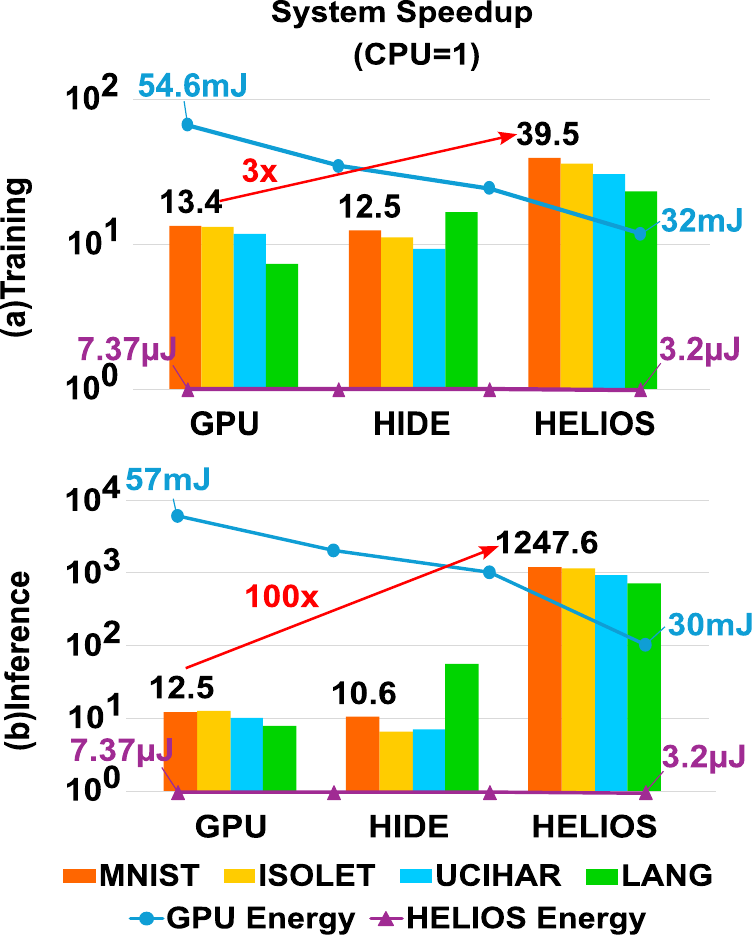}}
\caption{Speedup and energy improvements for end-to-end HDC tasks. }
\label{fig:system}
\end{figure}

\subsection{Encoding Latency \& Energy Improvements}

Fig.~\ref{fig:encoding_results} compares the latency and energy of the proposed HBM-based in-memory encoding with CPU and GPU implementations. 
To evaluate the latency of the proposed HBM In-DRAM Encoder (\Design), the binding and bundling operations are first mapped to their corresponding in-DRAM primitives, and their execution latency is derived based on \cite{seshadri2017ambit}. Using the execution timeline shown in Fig.~\ref{fig:timeline}, the latency for encoding a single sample is calculated and then scaled according to the dataset size to estimate the total training and inference time. For energy estimation, we assume a row activation energy of 1.8~$nJ$ for a 2~$KB$ row, following the characterization in \cite{chatterjee2017architecting}. The total encoding energy is obtained by computing the number of row activations required per sample and scaling this value to the full dataset.

During training, the proposed design achieves speedups of upto 2.9$\times$ over the GPU. The moderate improvement is due to serialized execution using a single bank. Training is intentionally restricted to one bank to avoid inter-bank routing and synchronization overhead associated with parallel updates to shared class HVs. Despite limited parallelism, training energy is reduced by more than four orders of magnitude due to in-memory execution and minimized data movement.

During inference, the architecture fully exploits bank-level parallelism, achieving speedups of upto 91.7$\times$ over the GPU. Energy consumption is similarly reduced from approximately 10 $mJ$ to 10 $\mu J$ per sample across all datasets. These gains result from performing encoding entirely within DRAM using TRA while leveraging the high internal bandwidth of HBM.

Overall, TRA-based in-memory encoding significantly improves both latency and energy efficiency. While training is serialized to eliminate routing overhead, inference benefits from full parallelism, resulting in substantial system-level improvements.

\subsection{End-to-end System Improvements}

Fig.~\ref{fig:system} summarizes the end-to-end latency and energy across MNIST, ISOLET, UCIHAR, and LANG. The HIDE \cite{mamdouh2025hide} configuration accelerates only the encoding stage in DRAM, while training and classification are performed on the host CPU. For MNIST, ISOLET, and UCIHAR, encoding accounts for approximately 90.67\% of total execution time. Although the encoding stage itself is heavily accelerated, the overall system still falls short of GPU performance due to host-memory communication overhead. As a result, HIDE achieves normalized training latencies of 9.2--12.5$\times$ and inference latencies of 6.8--10.6$\times$ relative to the CPU baseline, which remains slower than the GPU in these datasets.

The LANG dataset presents a different behavior. For LANG, encoding constitutes approximately 98\% of total execution time. Because nearly the entire workload is dominated by encoding, accelerating this stage in memory allows HIDE to surpass the GPU, achieving 16.7$\times$ training speedup and 57.3$\times$ inference speedup over the CPU baseline, compared to 7.2$\times$ and 8.1$\times$ for the GPU. This highlights that partial in-memory acceleration becomes increasingly effective as the workload becomes more encoding-dominated.

In contrast, the proposed \Design~architecture performs encoding, training, and inference entirely near-bank, eliminating off-chip data movement across all datasets. During training, \Design~achieves speedups of 23.2$\times$ to 39.5$\times$ over the CPU and 2.6$\times$ to 3.2$\times$ over the GPU. For inference, near-bank parallelism delivers substantially larger gains, reaching 744.1$\times$, 952.6$\times$, 1195.1$\times$, and 1247.6$\times$ speedup over the CPU for LANG, UCIHAR, ISOLET, and MNIST, respectively. This corresponds to 90.5$\times$ to 100.0$\times$ over the GPU.

These performance improvements also translate into significant energy savings. GPU inference consumes 30 to 57 $mJ$ per sample across the evaluated datasets, whereas near-bank execution requires only 3.2 to 7.37 $\mu J$, representing over three orders of magnitude reduction. Similar trends are observed during training. Note that \Design’s energy consumption is nearly identical for training and inference, as both phases utilize the same encoding and inference hardware. The additional training engine introduces only negligible overhead and does not result in a meaningful difference.

Overall, while HIDE \cite{mamdouh2025hide} can approach or even exceed GPU performance when encoding dominates the workload, its benefits are otherwise constrained by communication overhead. By executing the full HDC pipeline near the HBM banks, \Design~consistently removes this bottleneck and delivers substantially higher performance and energy efficiency across all datasets.


\subsection{Hardware Cost and Area Analysis}
Table \ref{tab:hardware} shows the hardware cost after scaling at 22nm tech node, a single classification unit occupies 6148.37$\mu m^2$ (0.0061$mm^2$) and consumes 0.03$W$ at 500$MHz$, while the training unit occupies 2335.53$\mu m^2$ (0.0023$mm^2$) and consumes 0.01$W$. The architecture instantiates 32 classification units to exploit bank-level parallelism and a single training unit for serialized updates. Even with 32 parallel classification units, the total logic footprint is approximately 0.20$mm^2$, which remains modest relative to the DRAM die budget of a HBM stack.

For comparison, prior work reports a PIM unit area of 0.712$mm^2$ capable of supporting GEMM-based DNN computation~\cite{lee2021hardware}. This comparison is not strictly equivalent because the reported PIM unit is designed to accelerate general matrix multiplication rather than HDC workloads. However, it provides a useful reference point for near-DRAM compute area. After scaling, a single classification unit in our design occupies 0.0061$mm^2$, which corresponds to less than 1\% of the reported PIM area. Even when 32 classification units are instantiated to exploit bank-level parallelism, the total area is approximately 0.20$mm^2$, which remains substantially smaller than the GEMM-capable PIM unit.

Importantly, the prior PIM design allocates area for computation by reducing the number of DRAM subarrays by half, effectively trading memory capacity for compute capability. In contrast, the proposed HDC-based near-bank architecture relies on lightweight bitwise and accumulation logic placed adjacent to DRAM banks, resulting in a much smaller hardware footprint. This allows near-bank HDC acceleration to be integrated on the DRAM die with minimal impact on available memory capacity, further highlighting the hardware efficiency advantage of HDC over conventional GEMM-based DNN architectures.

Overall, these results highlight the inherent hardware efficiency of HDC compared to conventional DNN architectures. By avoiding large MAC arrays required for GEMM, near-bank HDC acceleration achieves strong performance and energy gains while maintaining a modest area overhead and preserving DRAM resources.

\begin{table}[t]
\centering
\caption{Area and Power Comparison of Near-Bank HDC Units (Scaled to 22\,nm)}
\label{tab:hardware}
\begin{tabular}{lccc}
\hline
\textbf{Design} & \textbf{Area ($mm^2$)} & \textbf{Power ($W$)} \\
\hline
Classification Unit (1$\times$) & 0.0061 & 0.03 \\
Training Unit (1$\times$)       & 0.0023 & 0.01 \\
Classification Units (32$\times$) & 0.20 & 0.96 \\
\hline
\end{tabular}
\end{table}

\section{Conclusion}
\label{sec:Conclusion}

This paper presented HELIOS, a hyperdimensional in-HBM system that performs encoding, training, and inference entirely in-memory. By eliminating off-chip data movement and exploiting bank-level parallelism, \Design~achieves substantial performance gains. During training, it delivers up to 39.5$\times$ speedup over a CPU and up to 3$\times$ over a GPU, while inference sees even larger improvements, reaching up to 1247.6$\times$ over the CPU and up to 100.0$\times$ over the GPU. These performance gains are accompanied by energy reductions of over three orders of magnitude. Compared to prior GEMM-capable PIM designs, \Design~achieves its performance gains with minimal impact on memory capacity.

\section{Acknowledgments}
This material is based upon work supported by the National Science Foundation under Grant Number 2347019. Any opinions, findings, and conclusions or recommendations expressed in this material are those of the author(s) and do not necessarily reflect the views of the National Science Foundation.
\vspace{12pt}

\bibliography{Bibliography}

@inproceedings{moon2025rex,
  title={ReX-HD: A Deterministic ReRAM-Based Hyperdimensional Computing Framework for Edge Computing},
  author={Moon, Sabrina Hassan and Ahmed, Ahmed and Masum, Abu Kaisar Mohammad and Aygun, Sercan and Reis, Dayane},
  booktitle={Proceedings of the Great Lakes Symposium on VLSI 2025},
  pages={568--574},
  year={2025}
}

@inproceedings{rahimi2016hyperdimensional,
  title={Hyperdimensional biosignal processing: A case study for EMG-based hand gesture recognition},
  author={Rahimi, Abbas and Benatti, Simone and Kanerva, Pentti and Benini, Luca and Rabaey, Jan M},
  booktitle={2016 IEEE International Conference on Rebooting Computing (ICRC)},
  pages={1--8},
  year={2016},
  organization={IEEE}
}

@inproceedings{rahimi2016robust,
  title={{A robust and energy-efficient classifier using brain-inspired hyperdimensional computing}},
  author={Rahimi, Abbas and Kanerva, Pentti and Rabaey, Jan M},
  booktitle={Proceedings of the 2016 international symposium on low power electronics and design},
  pages={64--69},
  year={2016}
}

@article{ge2020classification,
  title={{Classification using hyperdimensional computing: A review}},
  author={Ge, Lulu and Parhi, Keshab K},
  journal={IEEE Circuits and Systems Magazine},
  volume={20},
  number={2},
  pages={30--47},
  year={2020},
  publisher={IEEE}
}

@article{aygun2023learning,
  title={{Learning from hypervectors: A survey on hypervector encoding}},
  author={Aygun, Sercan and Moghadam, Mehran Shoushtari and Najafi, M Hassan and Imani, Mohsen},
  journal={arXiv preprint arXiv:2308.00685},
  year={2023}
}

@inproceedings{hernandez2021onlinehd,
  title={{Onlinehd: Robust, efficient, and single-pass online learning using hyperdimensional system}},
  author={Hern{\'a}ndez-Cano, Alejandro and Matsumoto, Namiko and Ping, Eric and Imani, Mohsen},
  booktitle={2021 Design, Automation \& Test in Europe Conference \& Exhibition (DATE)},
  pages={56--61},
  year={2021},
  organization={IEEE}
}

@inproceedings{imani2019adapthd,
  title={{Adapthd: Adaptive efficient training for brain-inspired hyperdimensional computing}},
  author={Imani, Mohsen and Morris, Justin and Bosch, Samuel and Shu, Helen and De Micheli, Giovanni and Rosing, Tajana},
  booktitle={2019 IEEE Biomedical Circuits and Systems Conference (BioCAS)},
  pages={1--4},
  year={2019},
  organization={IEEE}
}

@inproceedings{imani2019binary,
  title={{A binary learning framework for hyperdimensional computing}},
  author={Imani, Mohsen and Messerly, John and Wu, Fan and Pi, Wang and Rosing, Tajana},
  booktitle={2019 Design, Automation \& Test in Europe Conference \& Exhibition (DATE)},
  pages={126--131},
  year={2019},
  organization={IEEE}
}

@inproceedings{seshadri2017ambit,
  title={{Ambit: In-memory accelerator for bulk bitwise operations using commodity DRAM technology}},
  author={Seshadri, Vivek and Lee, Donghyuk and Mullins, Thomas and Hassan, Hasan and Boroumand, Amirali and Kim, Jeremie and Kozuch, Michael A and Mutlu, Onur and Gibbons, Phillip B and Mowry, Todd C},
  booktitle={Proceedings of the 50th Annual IEEE/ACM International Symposium on Microarchitecture},
  pages={273--287},
  year={2017}
}

@article{schmuck2019hardware,
  title={{Hardware optimizations of dense binary hyperdimensional computing: Rematerialization of hypervectors, binarized bundling, and combinational associative memory}},
  author={Schmuck, Manuel and Benini, Luca and Rahimi, Abbas},
  journal={ACM Journal on Emerging Technologies in Computing Systems (JETC)},
  volume={15},
  number={4},
  pages={1--25},
  year={2019},
  publisher={ACM New York, NY, USA}
}

@article{shared_pim,
  title={{Shared-PIM: Enabling Concurrent Computation and Data Flow for Faster Processing-in-DRAM}},
  author={Mamdouh, Ahmed and Geng, Haoran and Niemier, Michael and Hu, Xiaobo Sharon and Reis, Dayane},
  journal={arXiv preprint arXiv:2408.15489},
  year={2024}
}

@inproceedings{aygun2024uhd,
  title={{uHD: Unary Processing for Lightweight and Dynamic Hyperdimensional Computing}},
  author={Aygun, Sercan and Moghadam, Mehran Shoushtari and Najafi, M Hassan},
  booktitle={2024 Design, Automation \& Test in Europe Conference \& Exhibition (DATE)},
  pages={1--6},
  year={2024},
  organization={IEEE}
}

@inproceedings{liu2019hdc,
  title={{Hdc-im: Hyperdimensional computing in-memory architecture based on rram}},
  author={Liu, Jialong and Ma, Mingyuan and Zhu, Zhenhua and Wang, Yu and Yang, Huazhong},
  booktitle={2019 26th IEEE International Conference on Electronics, Circuits and Systems (ICECS)},
  pages={450--453},
  year={2019},
  organization={IEEE}
}

@article{sabrina,
  title={{A Computing-in-Memory-based One-Class Hyperdimensional Computing Model for Outlier Detection}},
  author={Wang, Ruixuan and Moon, Sabrina Hassan and Hu, X Sharon and Jiao, Xun and Reis, Dayane},
  journal={IEEE Transactions on Computers},
  year={2024},
  publisher={IEEE}
}

@article{heddes2022torchhd,
  title={{Torchhd: An open-source python library to support hyperdimensional computing research}},
  author={Heddes, Mike and Nunes, Igor and Verg{\'e}s, Pere and Desai, Dheyay and Givargis, Tony and Nicolau, Alexandru},
  journal={arXiv preprint arXiv:2205.09208},
  year={2022}
}

@inproceedings{lisa,
  title={{Low-cost inter-linked subarrays (LISA): Enabling fast inter-subarray data movement in DRAM}},
  author={Chang, Kevin K and Nair, Prashant J and Lee, Donghyuk and Ghose, Saugata and Qureshi, Moinuddin K and Mutlu, Onur},
  booktitle={2016 IEEE International Symposium on High Performance Computer Architecture (HPCA)},
  pages={568--580},
  year={2016},
  organization={IEEE}
}

@inproceedings{hajinazar2021simdram,
  title={{SIMDRAM: A framework for bit-serial SIMD processing using DRAM}},
  author={Hajinazar, Nastaran and Oliveira, Geraldo F and Gregorio, Sven and Ferreira, Jo{\~a}o Dinis and Ghiasi, Nika Mansouri and Patel, Minesh and Alser, Mohammed and Ghose, Saugata and G{\'o}mez-Luna, Juan and Mutlu, Onur},
  booktitle={Proceedings of the 26th ACM International Conference on Architectural Support for Programming Languages and Operating Systems},
  pages={329--345},
  year={2021}
}

@inproceedings{oliveira2024mimdram,
  title={{MIMDRAM: An End-to-End Processing-Using-DRAM System for High-Throughput, Energy-Efficient and Programmer-Transparent Multiple-Instruction Multiple-Data Computing}},
  author={Oliveira, Geraldo F and Olgun, Ataberk and Ya{\u{g}}l{\i}k{\c{c}}{\i}, Abdullah Giray and Bostanc{\i}, F Nisa and G{\'o}mez-Luna, Juan and Ghose, Saugata and Mutlu, Onur},
  booktitle={2024 IEEE International Symposium on High-Performance Computer Architecture (HPCA)},
  pages={186--203},
  year={2024},
  organization={IEEE}
}

@article{liu2024reram,
  title={{A ReRAM-Based Processing-In-Memory Architecture for Hyperdimensional Computing}},
  author={Liu, Cong and Wu, Kaibo and Liu, Haikun and Jin, Hai and Liao, Xiaofei and Duan, Zhuohui and Xu, Jiahong and Li, Huize and Zhang, Yu and Yang, Jing},
  journal={IEEE Transactions on Computer-Aided Design of Integrated Circuits and Systems},
  year={2024},
  publisher={IEEE}
}

@article{lecun2010mnist,
  title={{MNIST handwritten digit database}},
  author={LeCun, Yann and Cortes, Corinna and Burges, CJ},
  journal={ATT Labs [Online]. Available: http://yann.lecun.com/exdb/mnist},
  volume={2},
  year={2010}
}

@book{cole1990isolet,
  title={{The ISOLET spoken letter database}},
  author={Cole, Ron and Muthusamy, Yeshwant and Fanty, Mark},
  year={1990},
  publisher={Oregon Graduate Institute of Science and Technology, Department of Computer~…}
}

@inproceedings{anguita2013public,
  title={{A public domain dataset for human activity recognition using smartphones.}},
  author={Anguita, Davide and Ghio, Alessandro and Oneto, Luca and Parra, Xavier and Reyes-Ortiz, Jorge Luis and others},
  booktitle={Esann},
  volume={3},
  pages={3},
  year={2013}
}

@inproceedings{chatterjee2017architecting,
  title={Architecting an energy-efficient dram system for gpus},
  author={Chatterjee, Niladrish and O’Connor, Mike and Lee, Donghyuk and Johnson, Daniel R and Keckler, Stephen W and Rhu, Minsoo and Dally, William J},
  booktitle={2017 IEEE International Symposium on High Performance Computer Architecture (HPCA)},
  pages={73--84},
  year={2017},
  organization={IEEE}
}

@article{jedecHBM,
  title={{JEDEC Standard JESD235D: High Bandwidth Memory DRAM (HBM1, HBM2)}},
  author={JEDEC Solid State Technology Association},
  journal={JEDEC standards and publications},
  year={2021}
}

@article{knudsen2008nangate,
  title={Nangate 45nm open cell library},
  author={Knudsen, Jesper},
  journal={CDNLive, EMEA},
  year={2008}
}

@INPROCEEDINGS{DeepScaleTool,
  author={Sarangi, Satyabrata and Baas, Bevan},
  booktitle={2021 IEEE International Symposium on Circuits and Systems (ISCAS)}, 
  title={DeepScaleTool: A Tool for the Accurate Estimation of Technology Scaling in the Deep-Submicron Era}, 
  year={2021},
  volume={},
  number={},
  pages={1-5},
  doi={10.1109/ISCAS51556.2021.9401196}}

@inproceedings{lee2021hardware,
  title={Hardware architecture and software stack for PIM based on commercial DRAM technology: Industrial product},
  author={Lee, Sukhan and Kang, Shin-haeng and Lee, Jaehoon and Kim, Hyeonsu and Lee, Eojin and Seo, Seungwoo and Yoon, Hosang and Lee, Seungwon and Lim, Kyounghwan and Shin, Hyunsung and others},
  booktitle={2021 ACM/IEEE 48th Annual International Symposium on Computer Architecture (ISCA)},
  pages={43--56},
  year={2021},
  organization={IEEE}
}

@article{sohn20161,
  title={A 1.2 V 20 nm 307 GB/s HBM DRAM with at-speed wafer-level IO test scheme and adaptive refresh considering temperature distribution},
  author={Sohn, Kyomin and Yun, Won-Joo and Oh, Reum and Oh, Chi-Sung and Seo, Seong-Young and Park, Min-Sang and Shin, Dong-Hak and Jung, Won-Chang and Shin, Sang-Hoon and Ryu, Je-Min and others},
  journal={IEEE Journal of Solid-State Circuits},
  volume={52},
  number={1},
  pages={250--260},
  year={2016},
  publisher={IEEE}
}

@inproceedings{kang2025sparsepim,
  title={SparsePIM: An Efficient HBM-Based PIM Architecture for Sparse Matrix-Vector Multiplications},
  author={Kang, Taewoon and Choi, Geonwoo and Suh, Taeweon and Koo, Gunjae},
  booktitle={Proceedings of the 39th ACM International Conference on Supercomputing},
  pages={495--512},
  year={2025}
}

@inproceedings{kwon202125,
  title={25.4 a 20nm 6gb function-in-memory dram, based on hbm2 with a 1.2 tflops programmable computing unit using bank-level parallelism, for machine learning applications},
  author={Kwon, Young-Cheon and Lee, Suk Han and Lee, Jaehoon and Kwon, Sang-Hyuk and Ryu, Je Min and Son, Jong-Pil and Seongil, O and Yu, Hak-Soo and Lee, Haesuk and Kim, Soo Young and others},
  booktitle={2021 IEEE International Solid-State Circuits Conference (ISSCC)},
  volume={64},
  pages={350--352},
  year={2021},
  organization={IEEE}
}

@inproceedings{mamdouh2025hide,
  title={HIDE: A Hyperdimensional In-DRAM Encoder for Fast and Energy-Efficient Classification},
  author={Mamdouh, Ahmed and Reis, Dayane},
  booktitle={2025 26th International Symposium on Quality Electronic Design (ISQED)},
  pages={1--7},
  year={2025},
  organization={IEEE}
}
\balance
\bibliographystyle{./my_abbrv.bst}

\end{document}